\documentclass[% 
preprint, 
twocolumn,
10pt,
superscriptaddress,
 showpacs,
 showkeys,
 amsmath,amssymb,
 aps, physrev,
floatfix,
]{revtex4-2}

\usepackage{graphicx}% Include figure files
\usepackage{dcolumn}% Align table columns on decimal point
\usepackage{bm}% bold math
\usepackage{color}
\usepackage[mathlines]{lineno}% Enable numbering of text and display math
\usepackage[dvipsnames]{xcolor}

\begin{document}

\preprint{APS/123-QED}

\title{\textbf{Large amplitude oscillations and invariants for collisional cold  electron-neutral plasma in a time-dependent harmonic Penning-Malmberg trap} 
}

\author{Luiz Gustavo Ferreira Soares} 
\email{Contact author: luiz.gf.soares@ufes.com}
\author{Thonimar V. Alencar}
\affiliation{Grupo de Física Teórica e Computacional, Departamento de Ciências Naturais, CEUNES, Universidade Federal do Espírito Santo (UFES), Rodovia Governador Mário Covas, Km 60, São Mateus, 29932-540, ES, Brasil}

\author{Ronaldo Thibes}
\affiliation{Grupo de Física Teórica e Computacional, Departamento de Ciências Naturais, CEUNES, Universidade Federal do Espírito Santo (UFES), Rodovia Governador Mário Covas, Km 60, São Mateus, 29932-540, ES, Brasil}
\affiliation{Departamento de Ciências Exatas e Naturais, Universidade
Estadual do Sudoeste da Bahia, BR-415, km 03, 45700-000 Itapetinga, BA, Brasil
}%$^\dagger$

\date{\today}

\begin{abstract}
We investigate a confined cold collisional plasma system in terms of a fluid model described by a set of partial differential equations, characterizing an adiabatic cooling process for a quasi-1D plasma imprisoned in a Penning-Malmberg harmonic trap in terms of a slow-varying time-dependent control frequency.  We show that a variational approach can reveal sensitive dynamical invariants as conserved quantities during the system time evolution.  The invariants are systematically obtained through Noether symmetries of a time-dependent effective Lagrangian,  which can be unraveled from solutions of specific nonlinear differential equations. 
The plasma dynamics is abridged in a set of differential equations
derived from variational principles, in which the Lagrangian formulation naturally incorporates collisional and
electrostatic self-interaction effects.  The collective behavior of the plasma constituents leads to an effective description in terms of time-dependent dynamical variables, furnishing a powerful framework for identifying symmetries, conserved quantities, and
invariants. In the case where the damping is weak, we use the WKB method to secure approximate analytical solutions {and compare them with numerical evaluations}. The conserved quantities are shown to connect the dynamics and the time modulation of the trap in an integrable way, resulting in a rigorous restriction
for the system evolution.
The invariance of the obtained conserved quantities is confirmed by WKB solutions for the plasma dynamics in the slowly varying frequency regime. 
\end{abstract}


\maketitle

\section{Introduction}
Trapping techniques with corresponding consistent mathematical modeling represent an essential tool for understanding low-temperature plasmas. 
With a fair amount of fundamental physics behind it and a wide range of technological application possibilities, the study of new features within such systems abounds in the recent literature \cite{kumar1980kinetic,hagelaar2005solving,salabas2002two,pitchford2013comparisons,alves2013comparisons,carbone2021data,tajudin2025electron,adamovich20222022,nascimento2020physicochemical, EduardoAragao2014, EduardoAragao2020}.  For a small representative sample, we mention  theoretical descriptions with kinetic or fluid approaches \cite{kumar1980kinetic,hagelaar2005solving,salabas2002two}, the obtainment of electron-neutral  scattering cross-sections in, e.g., 
electron-noble gas \cite{pitchford2013comparisons,alves2013comparisons},  electron swarm physics \cite{carbone2021data} and the development of up-to-date plasma  technologies \cite{tajudin2025electron,adamovich20222022,nascimento2020physicochemical}. In fact, the confinement of charged particles characterizes an important specialized branch of physics, reaching advanced levels of fine art techniques in modern physics \cite{ baker2024measurements, Smorra:2023lka, Leonhardt:2025gto}, concerning both particles (electrons or protons) and antiparticles (positrons or antiprotons) \cite{baker2024measurements,maero2015low,Smorra:2023lka, Leonhardt:2025gto}. As a consequence, the management, control, and operation of {non-neutral plasmas, e.g., electron-neutral plasmas,} have also benefited from those advances.  In particular, the use of nested Penning-Malmberg trap arrangements and the adiabatic cooling technique has proven especially effective \cite{gabrielse2007antiproton,gabrielse2011adiabatic, gould1995dynamics,baker2024measurements,malmberg1980long}.
In fact, Penning-Malmberg traps provide a controlled environment to investigate fine properties of low-dimensional charged plasmas, including phenomena such as diocotron modes \cite{peurrung1993limitation,soga2013mechanisms}, adiabatic evolution \cite{weber2010electrostatic,ahmadi2024adiabatic} and equilibrium profile formation \cite{peurrung1990nonneutral,finn1999compressional,danielson2006radial}. 

The adiabatic cooling procedure for axially confined plasmas uses  a harmonic potential near the trap center with a time-dependent, slowly reducing oscillation frequency.  The technique has been applied in atom cooling by lowering the standing-wave intensity \cite{chen1992adiabatic}, in  optical lattices by lowering the lattice light intensity \cite{kastberg1995adiabatic} and in electrically trapped polar
molecules \cite{englert2011storage}.
In the {\it quasi}-one-dimensional ({\it quasi}-1D) limit, realized when the plasma's radial extent is much smaller than its axial length, the system dynamics considerably simplifies, while exhibiting essential collective behavior. The dimensional reduction is typically achieved experimentally using strong magnetic fields \cite{davidson2001,dubin1999trapped} and highly elongated electrostatic well geometries \cite{bollinger1994nonneutral}, effectively freezing the transverse degrees of freedom. In that regime, the plasma can be described by one-dimensional fluid models, with the axial density and potential variations dominating its evolution. 

Thus, the ongoing state-of-the-art in plasma physics enables far more controlled investigations of {\it quasi}-one-dimensional charged and non-neutral systems across a range of dynamical regimes, which motivates some of our recent work \cite{haas2020nonlinear, f2021dynamics, AlencarSoareThibes2026, gustavo2026} and the current extension for a collisional dissipative cold plasma.  In this present endeavor, we investigate a hydrodynamic model describing a confined electron-neutral plasma in a time-dependent Penning-Malmberg trap \cite{maero2015low}, where the neutral particles are taken as a background gas. Our focus lies on the dynamical behavior of the electrons in terms of a fluid model description, in a system in which the cooling process is provided by collisions with the background gas and by adiabatic cooling. In the trapped electron-neutral plasma under consideration, only the electrons are subject to acceleration by the trap, resulting in far from local-thermal-equilibrium states.
Since the electron mass is at least three orders of magnitude lighter than the mass of atoms and molecules, the electrons possess much higher translational energy than the surrounding gas \cite{raizer1997gas}. This justifies a working assumption of a motionless neutral background.  Additionally, for experimentally relevant parameters in Penning–Malmberg traps, the electrostatic repulsion utterly surmounts thermal effects, and we can safely assume a cold electron-neutral plasma \cite{amoretti2002production,andresen2010trapped, knoop2014physics}. Furthermore, since ions are not included and the plasma is cold, transport and reaction effects are not taken into account.

Technically, the description of plasma systems in a {\it quasi}-1D limit can be achieved by variational and Lagrangian approaches \cite{whitham1965general,morrison1998hamiltonian,f2021dynamics, Haas:2018oxr}, particularly allowing the analytical treatment of the damped dynamics incorporating self-consistent Coulomb interactions and collision effects with massive neutral atoms \cite{fortov1999physics}.
In that scenario, non-neutral plasmas confined in time-dependent harmonic potentials, subject to a slowly varying trapping frequency adiabatic regime,  exhibit a rich nonlinear dynamical behavior \cite{manfredi2012adiabatic,haas2020nonlinear,f2021dynamics} that can be described by a reduced set of differential equations derived from variational principles \cite{morrison1998hamiltonian,f2021dynamics}.  As an important surplus bonus, we obtain a robust framework for identifying mathematical symmetries, conserved quantities, and dynamical invariants \cite{gustavo2026,AlencarSoareThibes2026,olver1993applications}.

Our present analysis considerably extends the variational treatment presented in \cite{gustavo2026,AlencarSoareThibes2026} to encompass the case of a cold collisional plasma, followed by a systematic search of Noether symmetries, including proper damping effects due to the plasma constituent collisions. We find explicit symmetry-induced conservation laws and perform the corresponding detailed calculations leading to physical invariants. 
It is interesting to see how abstract notions of differential geometry and symmetry, captured by Noether's theorem, lead to concrete measurable invariant quantities along the dynamical plasma evolution.
The conserved quantities constrain the non-neutral plasma dynamical evolution, whose linear distribution, pressure and temperature are characterized through two time-dependent functions abiding by corresponding consistent differential equations.  This can be clearly seen in terms of the numerical and WKB approximate solutions, which are worked out in detail along the article.

The current work is organized as follows. In Sec.~II below, we introduce the confined cold collisional plasma, discuss its characteristics in a Penning-Malmberg trap set up, and furnish a {\it quasi}-1D fluid model description in terms of a system of coupled partial differential equations.
In Sec.~III, we review the variational approach describing the plasma dynamics in terms of a proper Lagrangian function and show how a convenient physical ansatz leads to a fair approximation that reduces the plasma collective degrees of freedom to two time-dependent functions. 
In Sec.~IV, we obtain the damped WKB-type solutions for the plasma dynamics and compare them with the corresponding numerical solutions. 
After a brief review of the Noether invariance condition, in Sec.~V, we obtain continuous symmetries for the model and compute the corresponding Noether invariants.  We follow up with a brief discussion of the results in Sec.~VI in which we present a detailed comparison between the constancy of the obtained invariants and the energy evolution. 
We conclude with final remarks in Sec.~VII.

\section{The Confined Plasma}
The dynamical evolution of a {\it quasi}-1D collisional cold electron-neutral plasma trapped in a time-dependent confining potential $V_c(z,t)$ can be described  by a fluid model using three real functions $n(z,t)$, $v(z,t)$ and $\phi(z,t)$, respectively representing its particle number linear density, velocity field, and self-consistent electrostatic potential, interrelated through the PDE system
\begin{eqnarray}\label{1.a}
\frac{\partial n}{\partial t} + \frac{\partial}{\partial z}(nv) &=& 0\,, \\
\label{1.b}
\frac{\partial v}{\partial t} + v\frac{\partial v}{\partial z} + \nu v -  \frac{e}{ m}\frac{\partial \phi}{\partial z}&=&  -\frac{1}{m}\frac{\partial }{\partial z}V_c\,,\\
\label{1.c}
\frac{\partial^2 \phi }{\partial z^2} - \frac{e n}{\varepsilon_0 \Sigma_\perp}&=&0 \,.
\end{eqnarray}
%This model generalizes the one discussed in \cite{gustavo2026} which neglected collisional dissipative effects.
The electron-neutral plasma is distributed throughout space along a linear direction parametrized by the coordinate $z$, and evolves dynamically as a function of time $t$.  The additional parameters %present in (\ref{1.a})-(\ref{1.c}) 
  correspond to the electron mass $m$ with charge $-e$, vacuum permittivity $\varepsilon_0$, a dissipative coefficient $\nu$ representing the electron-neutral collisions damping rate, and $\Sigma_\perp$ denoting the fixed plasma surface area perpendicular to the $z$ direction. %\textcolor{red}{In physical terms, Eq. (\ref{1.a}) corresponds to the continuity equation, Eq. (\ref{1.b}) to the momentum equation characterizing fluid dynamics, and Eq. (\ref{1.c}) represents the usual electrostatic Poisson equation.}  

Due to  the small mass of the electrons, 
the relative velocity is dominated by their motion, and the electron-neutral collision frequency  can be considered as a function of the thermal electron energy. Therefore, the dissipative coefficient can be estimated as   
\begin{equation}\label{damp}
\nu=n_N<\sigma v>\approx n_N\sigma _{els}v_T
\end{equation}
 where the symbol $<~~>$ denotes the average, $n_N$ is the neutral  number (background gas) density, $\sigma_{els}$ is the elastic collision cross-section, $v_T=\sqrt{k_B\Theta_0/m}$ is the electron-thermal velocity,  with $k_B$ representing the universal Boltzmann's constant, and $\Theta_0$ corresponding to {a reference electron gas temperature, to be later defined}. {The electron-electron collisions do not contribute to the net momentum change.}

For the time-dependent confining potential, we use
\begin{equation}\label{1.c0}
{V}_c(z,t) =\frac{m\omega_0^2z^2}{2(1 + \Omega t)^{2\beta}}\,,
\end{equation}
providing
an adiabatic cooling regime, actually common in many relevant realistic models \cite{gabrielse2011adiabatic, manfredi2012adiabatic}, with positive inverse-time  dimensional constants  $\omega_0$ and $\Omega$ and a dimensionless constant $\beta$. 
For consistency, we consider further $\beta \leq 1$ and $\beta\Omega \ll \omega_0$,
ensuring the desired slowly varying energy regime.

In the current framework, the thermal effects are not relevant for the dynamical behavior of the system; despite this,
we can estimate the temperature of the electron-neutral plasma by treating it as an ideal gas.  Assuming further a polytropic equation of state, which can model different thermodynamic processes, the instantaneous temperature $\Theta$ can be tracked by the relation 
\begin{equation}\label{Temp}
\Theta=\Theta_0\bigg(\frac{n}{n_0}\bigg)^{\gamma-1}\,,
\end{equation}
 where $\gamma>0$ is the polytropic index and $n_0$ denotes a corresponding reference value for the linear number density.

\section{Variational Approach}
The real functions $(n, v, \phi)$, depending on the two independent real variables $(t,z)$, can be naturally considered as fields in a variational approach.  In fact, by introducing the velocity potential function $\theta(z,t)$ from which $v(t,z)$ can be derived as ${v}=\partial \theta/\partial z$, we may write the Lagrangian density function
\begin{eqnarray}\label{1.d}
\mathcal{L}&=&e^{\nu t}\bigg\{mn\bigg[\frac{1}{2}\bigg(\frac{\partial \theta}{\partial z} \bigg)^2+\frac{\partial \theta}{\partial t}+\nu\theta\bigg]+n(V_{c}-e\phi)\nonumber\\
&-&\frac{\epsilon_0\Sigma_\perp}{2}\bigg(\frac{\partial \phi}{\partial z}\bigg)^2\bigg\}\,,
\end{eqnarray}
and its corresponding action functional integrated in the linear direction $z$ and time $t$
\begin{equation} \label{S}
{\mathcal S}[\theta, n, \phi] =  \int dt\,dz
\, \mathcal{L}\,,
\end{equation}
such that the dynamics given by Eqs (\ref{1.a})-(\ref{1.c}) is obtained in terms of the standard stationary action principle applied to Eq.~(\ref{S}).

We consider a time-varying Gaussian distribution for the plasma linear density along $z$, with a time-dependent center $d(t)$ and the plasma's width $\alpha(t)$ given by
\begin{eqnarray}\label{1.e}
    n=\frac{N}{\sqrt{2\pi}\alpha}\exp\bigg[{-\frac{(z-d)^2}{2\alpha^2}}\bigg]\,,
\end{eqnarray}
where
$N$
denotes the total number of trapped particles.
The gaussian profile (\ref{1.e}) is  characteristic of  low collisionality and high ionization 
regimes, which we assume for the present approach, and is frequently used in the literature 
for plasmas and similar particle gasses \cite{AlencarSoareThibes2026, fer1,fer3,fer4,fer5}.  As a consequence, the relevant degrees of freedom are shifted to the plasma distribution center $d(t)$ and spreading width $\alpha(t)$ as functions of time.

Inserting (\ref{1.e}) back into Eq.~(\ref{1.a}), we obtain the differential equation
\begin{equation}
\alpha^2\frac{\partial v}{\partial z} -v(z-d) = \alpha \dot{\alpha} - (z-d)\dot{d}-(z-d)^2\frac{\dot{\alpha}}{\alpha}
\,,
\end{equation}
leading to an expression for the velocity $v(z,t)$ given by
\begin{equation}\label{1.f}
    v(z,t) = \frac{\dot{\alpha}(t)}{\alpha(t)}[z-d(t)]+\dot{d} \,,
\end{equation}
whose integration in $z$ gives
\begin{equation}\label{1.g}
\theta(z,t) = \frac{\dot{\alpha}(t)}{2\alpha(t)}[z-d(t)]^2+\dot{d}[z-d(t)]\,.
\end{equation}
The electrostatic potential $\phi(z,t)$ can be obtained from the Poisson equation (\ref{1.c}), once $n(t,z)$ is given by (\ref{1.e}).  In fact, integrating (\ref{1.c}) twice in $z$ leads to 
\begin{eqnarray}
   \phi(z,t)&=&\frac{ e N }{\epsilon_0\Sigma_\perp}\bigg[\frac{\alpha(t)}{\sqrt{2\pi}} \exp\bigg({-\frac{[z-d(t)]^2}{2\alpha^2(t)}}\bigg) \nonumber\\
   &+&\frac{z-d(t)}{2}{ \mbox{erf}}\bigg({\frac{z-d(t)}{\sqrt{2}\alpha(t)}}\bigg)\bigg]\,. \label{1.h}
\end{eqnarray}
%\textcolor{red}{Since there is no  global constant force in the whole system and by incorporating an arbitrary additive constant in the potential, we can set the two integration constants to zero.} 

Given the functional action (\ref{S}), we define an effective Lagrangian per unit mass and particle number $L_{eff}$ for the collisional electron-neutral plasma as
\begin{equation}\label{1.l0a}
    L_{eff}(d,\alpha,\dot{d},\dot{\alpha},t)\equiv
    -\frac{1}{m N }\int\mathcal{L} \, dz
    \,,
\end{equation}
with $\mathcal{L}$ given by the dissipative Lagrangian density \eqref{1.d}.  A direct $z$-integration using 
Eqs.~\eqref{1.e}, (\ref{1.g}) and (\ref{1.h}) gives, up to a total time derivative, the explicit-time-dependent expression
\begin{eqnarray}\label{1.l0}
    L_{eff}(d,\alpha,\dot{d},\dot{\alpha},t)&=&{e^{\nu t}}\bigg[\frac{1}{2}(\dot{\alpha}^2+\dot{d}^2)
    -{\cal U}(d,\alpha,t)\bigg]\,,
\end{eqnarray}
in which we have defined the time-dependent effective potential
\begin{equation}
    {\cal U}(d,\alpha,t) \equiv \frac{\omega^2(t)}{2}d^2 +
    \frac{\omega^2(t)}{2}\alpha^2-b\alpha\,,
\end{equation}
written in terms of the physical parameter
\begin{equation}\label{b}
b\equiv {Ne^2}/(2\sqrt{\pi}\epsilon_0m\Sigma_\perp)
\end{equation}
and the time-dependent frequency
\begin{equation} \label{omega(t)}
    \omega(t) \equiv {\omega_0}{(1+\Omega t)^{-\beta}} \,,
\end{equation}
with $\Omega$ and $\beta$ already defined in \eqref{1.c0}.
The effective Lagrangian \eqref{1.l0} characterizes a non-autonomous dynamical system describing the plasma center-of-mass and spreading width oscillating modes, whose time evolution we shall investigate in further detail along the remaining parts of the article. 
In the next section, we discuss the slow-time-varying damped WKB solutions appropriate for adiabatic cooling, followed by the investigation of their symmetry content in Sec. V.

\section{ Damped WKB Solution}
The equations of motion for the physical degrees of motion $d$ and $\alpha$ can be obtained directly from the 
Lagrangian function (\ref{1.l0}). For convenience, we 
introduce a dimensionless time evolution parameter $\tau\equiv\omega_0t$ and normalize $d \rightarrow \bar d\equiv d/d_0$ in terms of the initial position of the center of mass $d_0\equiv d(0)$.  The functional variation of $L_{eff}$ with respect to $\bar d$ furnishes the dynamics of the center of mass as governed by the non-autonomous differential equation
\begin{equation}\label{2.a0}
  \ddot{\bar d}+\bar\nu \dot{\bar{d}}+\bar\omega^2(\tau)\bar d=0\,,  
\end{equation}
with $\bar{\omega}(\tau)\equiv(1+\Omega/\omega_0 \,\tau)^{-\beta}$, $\bar \nu\equiv\nu\omega_0^{-1}$ and the overdot denoting derivative with respect to $\tau$.  All quantities present in \eqref{2.a0} are dimensionless.  Although linear, due to the time-dependent external frequency, Eq.~\eqref{2.a0} is non-trivial.  It characterizes the $\alpha$-independent plasma center-of-mass slow-decreasing frequency damped oscillations around the origin.
We next investigate its approximate solution in terms of the  Wentzel–Kramers–Brillouin (WKB) method for an arbitrarily varying frequency within the regime $\dot{\bar\omega}/{\bar\omega}^2 \ll 1$.  For this case, letting $d_{1,2}$ denote proper integration constants, we can write 
\begin{equation}\label{As}
    \bar d(\tau)=d_1D_1(\tau)+d_2D_2(\tau)\,,
\end{equation}
in terms of a pair of linearly independent approximate {weakly damped} WKB solutions given by
  \begin{equation}\label{A}
   D_1(\tau)= \frac{e^{-\frac{\bar\nu}{2}\tau}\cos\mathcal{T}(\tau)}{\sqrt{\omega_{eff}(\tau)}} \,,\,
   \end{equation}
   and
   \begin{equation}\label{B}
   D_2 (\tau)= \frac{e^{-\frac{\bar\nu}{2} \tau}\sin\mathcal{T}(\tau)}{\sqrt{\omega_{eff}(\tau)}}\,,
    \end{equation}
where
\begin{equation}
\mathcal{T}(\tau) = \int_{0}^{\tau}\omega_{eff}(\tau')d\tau' \,,
\end{equation}
and 
\begin{equation} \label{eq:freq_eff}
    \omega_{eff}(\tau)=\sqrt{\bar\omega^2(\tau)-\frac{\bar \nu^2}{4}}
\end{equation}
with Wronskian
\begin{equation}\label{W}
    W(D_1,D_2)\equiv D_1\dot D_2-\dot D_1 D_2 = e^{-\bar\nu \tau} \,.
\end{equation}
The approximate solution (\ref{As}) is valid under the condition
\begin{equation}
     \bigg(\frac{3}{4}\frac{\dot{\omega}_{eff}^2}{\omega^4_{eff}}-\frac{1}{2}\frac{\ddot{\omega}_{eff}}{\omega^3_{eff}}\bigg)=\mathcal{O}(\varepsilon^2)\,,
\end{equation}
which characterizes a weakly damped oscillator. In this case,
Eq.~\eqref{As} satisfies the differential equation \eqref{2.a0} faithfully for $\bar\nu<<\bar\omega$ in all times.

For initial conditions $\bar d(0)=1$ and $\dot{ \bar d}(0)=0$, from Eq. \eqref{As}, we have the particular solution  
\begin{equation} \label{eq:dispWKB}
   \bar d={\frac{e^{-\frac{\bar\nu}{2}\tau}}{\sqrt{\omega_{eff}(\tau)}}}\bigg[\sqrt{\omega_{eff0}}\cos\mathcal{T}+\frac{1}{2}\bigg(\frac{\dot{\omega}_{eff0}}{\omega_{eff0}^{3/2}}+\frac{\bar\nu}{\omega_{eff0}^{1/2}}\bigg)\sin\mathcal{T}\bigg]\,.
\end{equation}

\begin{figure}[ht!]
    \centering
    \includegraphics[width=\columnwidth]{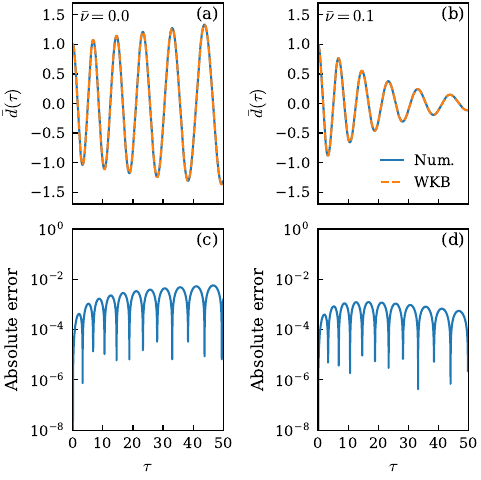}
    \caption{
        Temporal evolution of the center-of-mass displacement $\bar{d}(\tau)$, comparing the numerical solution with the WKB approximation, and corresponding absolute error between the two solutions. Panels (a) and (c) show the displacement and its absolute error
        for the undamped case ($\bar{\nu}=0$), while panels (b) and (d) present the corresponding results for the weakly damped case ($\bar{\nu}=0.1$). The remaining parameters are
        $\Omega/\omega_0 = 0.05$ and $\beta = 0.5$, with initial conditions $\bar{d}(0)=1$ and $\dot{\bar{d}}(0)=0$. The WKB approximation is in excellent agreement with the numerical
        integration for both damping regimes, with the absolute error remaining below $\mathcal{O}(10^{-2})$ throughout the evolution. The comparison with the undamped case confirms that, as expected,  the center of mass oscillates around the origin with a decrease in
        amplitude due to the presence of dissipation.
    }
    \label{fig:displacement}
\end{figure}

Figure~\ref{fig:displacement} presents a four-panel comparison of the center-of-mass displacement $\bar{d}(\tau)$ for the undamped ($\bar{\nu}=0$) and weakly damped ($\bar{\nu}=0.1$) regimes. Panels~(a) and~(b) compare the numerical solution (solid line) with the WKB approximation (dashed line) for $\bar{\nu}=0$ and $\bar{\nu}=0.1$, respectively. Panels~(c) and~(d) show the corresponding absolute errors on a logarithmic scale. In both cases, the WKB solution tracks the numerical integration faithfully, with a maximum error of $\mathcal{O}(10^{-3})$, confirming the validity of the adiabatic approximation $\dot{\bar{\omega}}/\bar{\omega}^2 \ll 1$ and $\bar{\nu}\ll\bar{\omega}$ for these parameters. The damping induces a gradual decay in the oscillation amplitude, while the undamped solution shows a small amplitude growth over the time window. 

Concerning the oscillating width mode $\alpha$ present in Eq.~(\ref{1.e}), we consider a similar normalization introducing $\bar\alpha\equiv\alpha/\alpha_0$, with $\alpha_0\equiv\alpha(0)$, and write the corresponding Euler-Lagrange equation obtained from Eq.~\eqref{1.l0} as
\begin{equation}\label{2.a1}
     \ddot{\bar{\alpha}}+\bar\nu\dot{\bar \alpha}+\bar{\omega}^2(\tau)\bar{\alpha}=\frac{\omega_p^2}{2\sqrt{\pi}\omega_0^2}\,,
\end{equation}
with the definition
\begin{equation}\label{2.a2}
\omega_p\equiv \sqrt{\frac{e^2N}{\epsilon_0\Sigma_\perp m\alpha_0}}\,.
\end{equation}
Alternatively, by introducing the auxiliary potential function
\begin{equation}\label{eq:effect-energy}
    \bar U(\bar\alpha,\tau) \equiv\frac{\bar{\omega}^2(\tau)}{2}\bar\alpha^2-\frac{\omega^2_p}{2\sqrt{\pi}\omega_0^2}\bar\alpha\,,
\end{equation}
the differential equation Eq.~\eqref{2.a1} can also be written as
\begin{equation}\label{alternativeedo}
    \ddot{\bar{\alpha}}+{\bar\nu}\dot{\bar \alpha}=-\frac{\partial \bar U}{\partial \bar\alpha}\,,
\end{equation}
representing a forced damped time-dependent harmonic oscillator. For a gentle collisional regime, it is also necessary that $\bar\nu<<\omega_p/\omega_0$; otherwise, a strongly damped plasma would barely remain in a 1D configuration, spoiling the model assumptions.

Eq.~(\ref{2.a1}) admits the WKB solution 
\begin{eqnarray} \label{eq:wkb-eletrostatic}
\bar\alpha&=&a_1A_1(\tau)+a_2 A_2(\tau)-\frac{\omega_p^2}{2\sqrt{\pi}\omega_0^2}A_1\int\frac{A_2}{W(A_1,A_2)}d\tau'\nonumber\\
&+&\frac{\omega_p^2}{2\sqrt{\pi}\omega_0^2}A_2\int\frac{A_1}{W(A_1,A_2)}d\tau' \,,
\end{eqnarray}
where $a_{1,2}$ are two integration constants and $A_{1,2}$ are WKB solutions of the homogeneous equation associated with Eq.~(\ref{2.a1}).   
The latter can be written in the forms  (\ref{A}) and \eqref{B}. Considering the initial conditions $\bar\alpha(0)=1$, $\dot{\bar\alpha}(0)=0$, this leads to the explicit form 
\begin{eqnarray}
     \bar\alpha &=& {\frac{e^{-\frac{\bar\nu}{2}\tau}}{\sqrt{\omega_{eff}(\tau)}}}\bigg[\sqrt{\omega_{eff0}}\cos\mathcal{T}(\tau) \nonumber\\
     &+& \frac{1}{2}\bigg(\frac{\dot{\omega}_{eff0}}{\omega_{eff0}^{3/2}}+\frac{\bar\nu}{\omega_{eff0}^{1/2}}\bigg)\sin\mathcal{T}(\tau) \nonumber\\
 &+&\frac{\omega_p^2}{2\sqrt{\pi}\omega_{0}^2} \sin\mathcal{T}(\tau)\int_{0}^{\tau}\frac{e^{\frac{\bar \nu}{2}\tau'}\cos\mathcal{T}(\tau')d\tau'}{\sqrt{\omega_{eff}(\tau')}}\nonumber\\
 &-& \frac{\omega_p^2}{2\sqrt{\pi}\omega_{0}^2} \cos\mathcal{T}(\tau)\int_{0}^{\tau}\frac{e^{\frac{\bar \nu}{2}\tau'}\sin\mathcal{T}(\tau')d\tau'}
 {\sqrt{\omega_{eff}(\tau')}} \bigg] 
 \,.
\end{eqnarray}

In order to ensure that electrostatic repulsion prevents the solution from collapsing with $\bar\alpha \to 0$, a further condition must be satisfied, namely, one of the zeros of the potential from  (\ref{eq:effect-energy}) must be greater than the initial value of the normalized plasma width.  That can be stated more precisely as
\begin{equation}
    \frac{\omega^2_p}{\omega^2_0}>\sqrt{\pi}\bar\alpha(0)\,,
\end{equation}
securing that, for the adopted initial conditions, the solution stays in the parabolic potential well in the range $0<\bar\alpha<1$. Otherwise, $\bar\alpha$  would collapse with the solution assuming non-positive values.
\begin{figure}[ht!]
    \centering
    \includegraphics[width=\columnwidth]{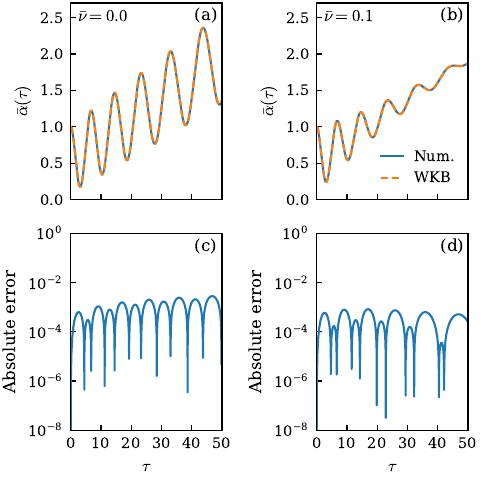}
    \caption{Temporal evolution of the spreading width $\bar{\alpha}(\tau)$, comparing the numerical solution with the WKB solution, and corresponding absolute error between the numerical solution and WKB approximation. Panels (a) and (c) show the solution and error for the undamped case ($\bar{\nu}=0$), while (b) and (d) present the damped case ($\bar{\nu}=0.1$). The remaining parameters are $\Omega/\omega_0 = 0.05$, $\beta = 0.5$, and $\omega_p/\omega_0 = 1.4$. The WKB approximation is in good agreement with the numerical integration for both damping regimes.}
    \label{fig:alpha}
\end{figure}
Panel (a) of Figure~\ref{fig:alpha} compares the numerical solution and the WKB approximation for $\bar{\alpha}(\tau)$ for the undamped case ($\bar{\nu}=0$), while panel (b) shows the same comparison for
the weakly damped case ($\bar{\nu}=0.1$). Panels (c) and (d) display the corresponding absolute errors on a logarithmic scale. The WKB approximation exhibits excellent agreement with the direct numerical
integration of Eq.~\eqref{2.a1}, with the absolute error remaining around $\mathcal{O}(10^{-3})$ throughout the entire time evolution. The error shows a characteristic oscillatory behavior, with local
maxima occurring near the extrema of $\bar{\alpha}(\tau)$ and minima appearing at the zero-crossings. This pattern is consistent with the WKB method's inherent limitations when describing rapid variations in
amplitude, though the overall accuracy remains high. This validates the adiabatic approximation underlying the WKB solution, $\dot{\bar\omega}/\bar\omega^2 \ll 1$ and $\bar\nu \ll \bar\omega$, throughout the evolution. The forcing term $\omega_p^2/(2\sqrt{\pi}\omega_0^2)$ introduces a non-trivial baseline shift in $\bar{\alpha}(\tau)$, preventing the complete decay to zero that would occur in the unforced case, and the WKB approximation captures this {\it quasi}-equilibrium behavior accurately even after many oscillation periods. Typical experimentally admissible parameters in Penning--Malmberg traps, $\alpha_0= 5\,\mathrm{cm}$, $N=10^5$ confined electrons, with a circular cross section of radius $2\,\mathrm{mm}$, result in a number density of $1.59 \times 10^{11}\,\mathrm{m^{-3}}$ and plasma
frequency $\omega_p = 2.25 \times 10^7\,\mathrm{rad/s}$, i.e., $\omega_p/2\pi \approx 3.6\,\mathrm{MHz}$. A comparison between both scenarios shows that, with  non-null weak damping, the plasma's width oscillates with less growth, providing a more stable way to control the confined plasma. It is important to stress that the  plasma trajectories, in the variational approach, are fully described by the evolution of the equations (\ref{2.a0}) and (\ref{2.a1}), independently of the weak damping assumption.

Concerning the center of the plasma temperature $\Theta$, conveniently taking $n_0=N/(\sqrt{2}\pi\alpha_0)$ and using Eqs.~(\ref{Temp}) and (\ref{eq:wkb-eletrostatic}), we have
\begin{equation}
    \frac{\Theta}{\Theta_0}={\bar\alpha^{(1-\gamma)}}  \,.
\end{equation}
At this point, we define the reference value $\Theta_0$ as corresponding to the temperature on the center of the trap, given a initial plasma width.

\begin{figure}[ht!]
    \centering
    \includegraphics[width=\columnwidth]{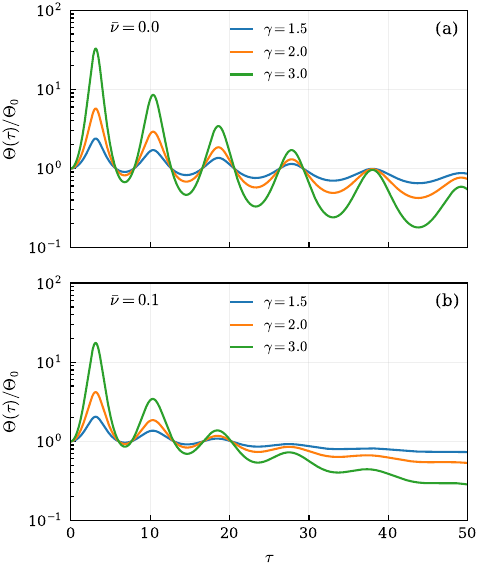}
    \caption{Normalized temperature $\Theta(\tau)/\Theta_0$ as a function of the scaled time $\tau$ for different values of the polytropic exponent $\gamma$, obtained from the WKB approximation for the spreading width $\bar{\alpha}(\tau)$. Panel (a) shows the undamped case ($\bar{\nu}=0$) and panel (b) the damped case ($\bar{\nu}=0.1$). The remaining parameters are $\Omega/\omega_0 = 0.05$, $\beta = 0.5$, and $\omega_p/\omega_0 = 1.4$.}
    \label{fig:temp}
\end{figure}
Figure \ref{fig:temp} shows the time evolution of the normalized temperature $\Theta(\tau)/\Theta_0$ obtained from the WKB solution for $\bar{\alpha}(\tau)$, for different values of the polytropic index $\gamma$, for the undamped case, $\bar \nu=0$, in Fig. 3(a) and for the weakly damped case, $\bar\nu=0.1$, in Fig. 3(b). As the plasma expands due to the progressive weakening of the trapping potential, the temperature decreases for $\gamma>1$, reflecting the adiabatic cooling. Notably, larger values of $\gamma$ lead to a stronger suppression of the temperature. Moreover, a comparison between the undamped and damped cases shows that damping provides fewer variations and peaks in temperature over time, contributing to achieving thermalization faster, insofar as the amplitude oscillations of the plasmas decrease. The temperature peaks correspond to local minima of the plasma's width oscillations. Although the overall magnitude of $\Theta(\tau)$ decreases with increasing $\gamma$, the nonlinear dependence enhances the sensitivity of the temperature to the oscillatory breathing dynamics of the plasma width, and for a larger polytropic index $\gamma\geq3$, it leads to a smaller final temperature.

\section{DYNAMICAL INVARIANTS}
In this section,  we investigate the symmetries of the  effective Lagrangian and the corresponding conserved quantities.  We shall employ Noether's first theorem \cite{Noether} along the lines of \cite{lutzky1978noether,ray1982invariants,ray1979noether,haas2023noether,haas2024damped}.  In general terms,
consider a set of $\epsilon$-parameterized infinitesimal transformations of the form
\begin{equation}\label{IT}
\begin{cases}
    \tau ~~\longrightarrow~~ t'=t+\epsilon T(x_i,t)\,,
\\
x_i ~~ \longrightarrow~~ x_i'=x_i+\epsilon\eta_{i}(x_i,t)\,,
\end{cases}
\end{equation}
with $x_i$ representing relevant coordinates indexed by $i$.  To characterize a symmetry of the action
\begin{equation}\label{S31}
S = \int dt \, L(x_i,\dot{x}_i,t) \,,
\end{equation}
the open functions $T=T(x_i,t)$ and $\eta_i=\eta_i(x_i,t)$ must satisfy the celebrated Noether condition
\begin{equation}\label{IM}
    G^{[1]}L+\dot T L=\frac{\partial F}{\partial t}+\dot{x}_i\frac{\partial F}{\partial x_i}
\end{equation}
in which $G^{[1]}$ denotes the first prolonged infinitesimal symmetry generator 
given by 
\begin{equation}\label{G1}
   G^{[1]}= G+(\dot \eta_{i} - \dot T \dot{x}_i)\frac{\partial}{\partial \dot{x}_i}\,,
\end{equation}
in terms of its corresponding zero-order generator 
\begin{equation}\label{G}
    G=T\frac{\partial}{\partial t}+\eta_{i}\frac{\partial}{\partial x_i}\,,
\end{equation}
for a suitable existing function $F=F(x_i,t)$.  

Noether's theorem ensures that, for each existing assortment of functions  $T$, $\eta_i$ and $F$  satisfying \eqref{IM}, we have an associated invariant
\begin{equation}\label{Inv}
     I=T\bigg(\dot{x}_i \frac{\partial L}{\partial \dot{x}_i}-L\bigg)-\eta_{i}\frac{\partial L}{\partial \dot{x}_i}+F
\end{equation}
satisfying $\dot I=0$.  This leads to the central idea, which is to find solutions $T$, $\eta_i$ and $F$ for \eqref{IM} considered as a differential equation, and then obtain the explicit expressions for the corresponding invariants \eqref{Inv}. Since the two evolution modes are decoupled in the effective Lagrangian \eqref{1.l0}, we can split our analysis into two parts as follows.

\subsection{Center of Mass}
For the center of mass mode, from the $(d,\dot d)$-dependent part of Eq.~\eqref{1.l0}, using the dimensionless variables from the previous section, we define
\begin{equation}\label{L1}
     L_1(\bar d,\dot{\bar d},\tau) = e^{\bar\nu \tau}\bigg(\frac{\dot{\bar d}^2}{2}-\frac{\bar\omega^2(\tau)}{2}\bar {d}^2\bigg)\,,
\end{equation}
and consider an $\epsilon$-parameterized transformation of the form
\begin{equation}\label{TCM}
\begin{cases}
    \tau ~~\longrightarrow~~ \tau'=\tau+\epsilon T(\bar d,\tau)\,,
\\
\bar d ~~ \longrightarrow~~  \bar d'=\bar d+\epsilon X(\bar d,\tau)\,, 
\end{cases}
\end{equation}
with functions $T(\bar d,\tau)$ and $X(\bar d,\tau)$ to be determined.

Substituting (\ref{TCM}) and \eqref{L1} into the Noether symmetry condition Eq.~\eqref{IM}, with a corresponding notation adjustment, we obtain
\begin{eqnarray}\label{NC1}
    e^{{\bar \nu} \tau}\Big[ -\frac{T_{\bar d}}{2}{\dot {\bar d}}^3 + M(\bar d,\tau) {\dot {\bar d}}^2 + N(\bar d,\tau) {\dot {\bar d}} 
     \nonumber\\
     + P(\bar d,\tau) \Big] = F_{\bar d} {\dot {\bar d}} + F_{\tau} \,,
\end{eqnarray}
with
\begin{equation}
    M(\bar d,\tau) \equiv X_{\bar d} + \frac{{\bar \nu} T - T_\tau}{2}
    \,,
\end{equation}
\begin{equation}
    N(\bar d,\tau) \equiv X_\tau - \frac{{\bar\omega}^2 T_{\bar d} {\bar d}^2}{2}
    \,
\end{equation}
and
\begin{equation}
    P(\bar d,\tau) \equiv - {\bar\omega}^2 X {\bar d} - {\bar\omega} {\dot{\bar\omega}}T{\bar d}^2
    - (T_\tau + {\bar\nu}T) \frac{{\bar\omega^2}{\bar d}^2}{2}
    \,.
\end{equation}
Hence,
from Eq.~\eqref{NC1} we infer that
\begin{equation}
    T=T(\tau)\,,\,\,
\end{equation}
\begin{equation}
    X(\bar d,\tau)=\frac{(\dot T-\bar\nu T)}{2}\bar d-X_1(\tau)\,,
\end{equation}
with $T$ satisfying the non-autonomous third-order differential equation
\begin{equation}\label{T0}
   \dddot T+(4\bar\omega^2-\bar\nu^2)\dot T+4\bar\omega\dot{\bar \omega } T=0\,,
\end{equation}
and
\begin{equation}
    F(\bar d,\tau)=\frac{e^{\bar\nu \tau}(\ddot T-\bar\nu \dot T)}{4}\bar d^2-e^{\bar\nu \tau}\dot X_1\bar d \,,
\end{equation}
with $X_1(\tau)$ denoting a time-dependent function satisfying 
\begin{equation}
    \ddot X_1+\bar\nu \dot X_1+ \bar\omega^2(\tau)X_1=0\label{X1}\,.
\end{equation}
Once Noether's condition is fulfilled, the above results lead to the obtainment of a first invariant quantity which, from Eq.~\eqref{Inv}, can be expressed as
\begin{eqnarray}\label{Ibar}
    \bar I&\equiv&\frac{e^{\bar\nu \tau}}{2}\bigg[T\dot {\bar d}^2-(\dot T-\bar\nu T)\dot {\bar d}\bar d+ 2 X_1 \dot{\bar d}
    \nonumber\\&&
    +(\ddot T -\bar\nu \dot T+2\bar\omega^2T)\frac{\bar d^2}{2}
    - 2 \dot{X}_1 \bar d
    \bigg]\,.
\end{eqnarray}
Due to the fact that $X_1$ and $\bar d$ satisfy the same differential equation \eqref{2.a0} or \eqref{X1},
the quantity $e^{\bar\nu \tau}W(X_1,\bar d)$, constructed from their Wronskian \eqref{W}, is independently conserved.  Thus, we can extract the trivial part from \eqref{Ibar} and write the invariant
\begin{equation}\label{I}
    I\equiv \frac{e^{\bar\nu \tau}}{2}\bigg[T\dot {\bar d}^2-(\dot T-\bar\nu T)\dot{ \bar d} \bar d+(\ddot T -\bar\nu \dot T+2\bar\omega^2T)\frac{\bar{d}^2}{2}\bigg]
    \,.
\end{equation}
It is interesting to see that the third-order differential equation for $T$ can be exactly integrated once.  In fact, performing the change of variables
\begin{equation}
T=\rho^2e^{\bar \nu \tau}\,,\label{rho2}
\end{equation}
in Eq.~\eqref{T0}
and integrating the resulting expression in $\tau$ we obtain 
\begin{equation}\label{P}
   \ddot \rho+\bar \nu\dot \rho+\bar \omega^2\rho=\frac{k_1e^{-2\bar \nu \tau}}{\rho^3}\,,
\end{equation}
which can be recognized as a generalized damped time-dependent Pinney equation with $k_1$ standing for an integration constant.
In this fashion, using Eqs.~\eqref{rho2} and \eqref{P}, the invariant \eqref{I} can be rewritten as
\begin{equation}\label{I_int}
    I=\frac{e^{2\bar \nu\tau}}{2}(\rho\dot {\bar{d}}-\dot\rho \bar d)^2+\frac{k_1}{2}\bigg(\frac{\bar d}{\rho}\bigg)^2
    \,.
\end{equation}
Therefore, the quantity above represents an invariant quantity, that remains constant along the system time evolution.  This can be explicitly checked by observing that $G^{[1]}I=0$.   {The invariant $I=I(\bar d,\dot{\bar d},\tau)$ defines a time-dependent plane in configuration space $(\bar d,\dot{\bar d})$ leaving the action invariant. Remarkably, it is possible to make a further transformation of variables and rescale in time, accordingly
\begin{equation}
    \bar Q=\frac{\bar d}{\rho}\,,\,\,\dot{\bar Q}=\rho\dot {\bar{d}}-\dot\rho \bar d\,,\,\,d\tau=\rho^2e^{\bar \nu \tau}d\tau'\,, 
\end{equation}
and the previous invariant can be cast into the form
\begin{equation}
    I(\bar Q,\dot{\bar Q},\tau')=\frac{\dot{\bar Q}^2}{2}+\frac{k_1\bar Q^2}{2}\,,
\end{equation}
which, for $k_1>0$,  describes the conservation of energy of an harmonic oscillator with frequency $k_1^{1/2}$ in the configuration space $(\bar Q,\dot{\bar Q})$.}

\subsection{Plasma’s spreading width}
Concerning the standard deviation of the plasma distribution, with time evolution described by $\alpha(t)$, we now turn to 
the $(\alpha,\dot \alpha)$-dependent part of Eq.~\eqref{1.l0}.  In terms of the dimensionless variables previously defined, from Eq.~\eqref{1.l0}, we depict the relevant piece and define
\begin{eqnarray}\label{L2}
     L_2(\bar \alpha,\dot{\bar \alpha},\tau) &=& e^{\bar\nu \tau}\bigg(\frac{\dot{\bar \alpha}^2}{2}
     -\frac{\bar\omega^2(\tau)}{2}\bar \alpha^2
     +\frac{\omega_p^2}{2\sqrt{\pi}\omega_0^2}\bar\alpha
     \bigg).
\end{eqnarray}
Looking for symmetries, we
investigate the effect of $\epsilon$-parametrized transformations of the form
\begin{equation}\label{TC}
\begin{cases}
    \tau ~~\longrightarrow~~ \tau'=\tau+\epsilon T(\bar\alpha,\tau)\,,
\\
\bar\alpha ~~ \longrightarrow~~ \bar\alpha'=\bar\alpha+\epsilon Y(\bar\alpha,\tau)\,,
\end{cases}
\end{equation}
applied to \eqref{L2}.
Demanding the Noether symmetry condition \eqref{IM}, with a corresponding notation adjustment for Eqs.~\eqref{L2} and \eqref{TC}, and proceeding along similar lines as in the center of mass analysis, the above functions 
$T(\bar\alpha,\tau)$ and $Y(\bar\alpha,\tau)$ are found to satisfy
\begin{equation}
    T=T(\tau)\,,\,\,Y=\frac{(\dot T-\bar\nu T)}{2}\bar\alpha-Y_1(\tau)\,,
\end{equation}
for a gauge function 
\begin{equation}
    F=\frac{e^{\bar\nu \tau}(\ddot T-\bar\nu \dot T)}{4}\bar\alpha^2-{e^{\bar\nu \tau}} \dot Y_1 \bar\alpha+e^{\bar\nu \tau}F_1(\tau)\,,
\end{equation}
with $F_1(\tau)$ and $Y_1(\tau)$ constrained by
\begin{eqnarray}\label{65}
     &&\ddot Y_1+\bar\nu\dot Y_1+\bar\omega^2Y_1=-\frac{\omega_p^2}{4\sqrt{\pi}\omega_0^2}(3\dot T+\bar\nu T)\,,\\
&&\dot F_1+\bar\nu F_1=-\frac{\omega_p^2}{2\sqrt{\pi}\omega_0^2}Y_1\,,
\end{eqnarray}
and for the time transformation
\begin{equation}\label{T}
   \dddot T+(4\bar\omega^2-\bar\nu^2)\dot T+4\bar\omega\dot{\bar \omega} T=0\,.
\end{equation}
Eq.~\eqref{65} can be directly integrated to
\begin{equation}
F_1(\tau)=e^{-\bar\nu \tau}c_1
-{\frac{\omega_p^2e^{-\bar\nu \tau}}{2\sqrt{\pi}\omega_0^2}}\int e^{\bar\nu \tau'} Y_1(\tau')d\tau'\,,
\end{equation}
with $c_1$ standing for an integration constant.

Note that the differential equation \eqref{T} is formally equivalent to (\ref{T0}).  Thus, the whole previous analysis is applicable, including the transformation of variables (\ref{rho2}) and the consequent first integration.

Once we have obtained a symmetry transformation satisfying Noether's condition, we can write down a conserved quantity associated with \eqref{TC}.  With an obvious notation adjustment, from Eq.\,(\ref{Inv}), we obtain the explicit invariant
\begin{eqnarray}\label{J}
    J&=&\frac{e^{\bar\nu \tau}}{2}\bigg[T\dot{\bar\alpha}^2-(\dot T-\bar\nu T){\dot{\bar\alpha} \bar\alpha}\nonumber\\
    &+&(\ddot T -\bar\nu\dot T+2\bar\omega^2T)\frac{\bar\alpha^2}{2}\bigg]+e^{\bar\nu \tau}(Y_1\dot{\bar\alpha}-\dot Y_1\bar\alpha)\nonumber\\
       &-&\frac{\omega_p^2e^{\bar\nu \tau}}{2\sqrt{\pi}\omega_0^2}T{\bar\alpha}-\frac{\omega_p^2}{2\sqrt{\pi}\omega_0^2}\int e^{\bar \nu \tau'}Y_1(\tau')d\tau'
\end{eqnarray}
 which, in terms of $\rho$ as in Eq.~\eqref{rho2}, can be recast as
 \begin{eqnarray}\label{J_int}
    J&=& \frac{e^{2\bar\nu \tau}}{2}(\rho\dot{\bar\alpha}-\bar\alpha\dot{\rho})^2+\frac{k_2}{2}\bigg(\frac{\bar\alpha}{\rho}\bigg)^2+e^{\bar\nu \tau}(Y_1\dot{\bar\alpha}-\dot Y_1\bar\alpha)\nonumber\\
    &-&\frac{\omega_p^2e^{2\bar\nu \tau}}{2{\sqrt{\pi}}\omega_0^2}{\rho^2}{\bar\alpha}-\frac{\omega_p^2}{2\sqrt{\pi}\omega_0^2}\int e^{\bar \nu \tau'}Y_1(\tau')d\tau'\,.
 \end{eqnarray} 
 It is worth noticing that the above invariant generalizes previously known results for forced damped time-dependent harmonic oscillators with explicit damping dependence \cite{ray1982invariants}.
The action of the first prolongation symmetry generator group on the invariant of the plasma's spreading width in the electrostatic case  yields $G^{[1]} J =0$, confirming its time evolution conservation.

\section{DISCUSSION}

\begin{figure}[ht!]
    \centering
    \includegraphics[width=\columnwidth]{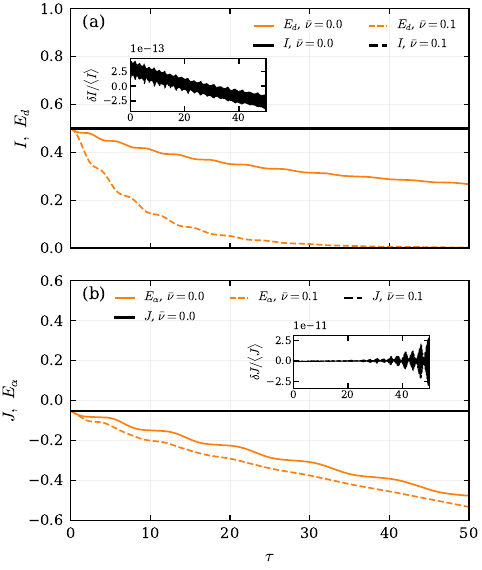}
    \caption{Conservation of the Noether invariants along the numerical solutions $\bar d(\tau)$ and $\bar\alpha(\tau)$, for the undamped ($\bar\nu=0$, solid) and weakly damped ($\bar\nu=0.1$, dashed) cases. Panel~(a): center-of-mass invariant $I$, Eq.~\eqref{I}, compared with the energy $E_d$, whose expression is given in the text. Panel~(b): width invariant $J$, Eq.~\eqref{J}, compared with the energy $E_\alpha$, also defined in the text. Insets: relative deviations from the time-averaged values, $\delta I/\langle I\rangle$ and $\delta J/\langle J\rangle$, which remain below $10^{-10}$. The auxiliary functions $T$ and $Y_1$ were obtained from Eqs.~\eqref{T0} and \eqref{65}, with $T(0)=1$, $\dot T(0)=\ddot T(0)=0$, and $Y_1(0)=\dot Y_1(0)=0$. Parameters: $\Omega/\omega_0=0.05$, $\beta=0.5$, and $\omega_p/\omega_0=1.4$.}
    \label{fig:invariants}
\end{figure}

The conservation of the invariants $I$ and $J$, given by Eqs.~\eqref{I} and \eqref{J}, is verified numerically in Fig.~\ref{fig:invariants}. The equations for $\bar d$, $\bar\alpha$, $T$, $Y_1$ and the integral term of Eq.~\eqref{J} were integrated simultaneously up to $\tau=50$, so no numerical differentiation of the solutions is needed, using the parameters of the previous figures ($\Omega/\omega_0=0.05$, $\beta=0.5$, $\omega_p/\omega_0=1.4$). To show that the conservation is nontrivial, each invariant is plotted together with quantities that are not conserved -- the equivalent of the respective energies. 

In panel~(a), $I$ is compared with the instantaneous energy of the center-of-mass mode, $E_d\equiv\tfrac12(\dot{\bar d}^2+\bar\omega^2\bar d^2)$. Even for $\bar\nu=0$, $E_d$ decreases from $0.5$ to about $0.27$ because the trap frequency $\bar\omega(\tau)$ changes in time, while for $\bar\nu=0.1$ it decays almost to zero due to the collisional damping; $I$, in contrast, remains equal to its initial value $1/2$ in both cases. Although $E_d$ does not contain $\bar\nu$ explicitly, it is evaluated along $\bar d(\tau)$, and $dE_d/d\tau=-\bar\nu\,\dot{\bar d}^2+\bar\omega\dot{\bar\omega}\,\bar d^2$, so it decreases both because of the damping and because of the time dependence of the trap.

In panel~(b), $J$ is compared with the energy of the width mode, $E_\alpha \equiv \tfrac12\dot{\bar\alpha}^2+\tfrac12\bar\omega^2\bar\alpha^2-\frac{\omega_p^2}{2\sqrt\pi\,\omega_0^2}\bar\alpha$. Although $E_\alpha$ varies appreciably, the Noether invariant $J$ remains constant at its initial value, $J(0)=\frac12-\frac{\omega_p^2}{2\sqrt{\pi}\,\omega_0^2}\approx -0.0529$. As for $I$, the initial value of $J$ is independent of the damping parameter $\bar\nu$, since $e^{\bar\nu\tau}=1$ and $\bar\omega(0)=1$ at $\tau=0$. The insets show the relative deviations $\delta I/\langle I\rangle$ and $\delta J/\langle J\rangle$ from the time-averaged values: the maximum relative variation is of order $10^{-12}$ for $I$ and ranges from $10^{-12}$ ($\bar\nu=0$) to $6\times10^{-11}$ ($\bar\nu=0.1$) for $J$, which is at the level of the integration error. The larger value found for $J$ with damping is attributed to the amplification of this error by the factor $e^{\bar\nu\tau}$ in Eq.~\eqref{J}. As an independent check, the invariants were also evaluated in the forms of Eqs.~\eqref{I_int} and \eqref{J_int}, written in terms of the solution $\rho$ of the generalized damped Pinney equation, with $T=\rho^2e^{\bar\nu\tau}$. The constant $k_1=k_2$ obtained from the first integral of Eq.~\eqref{T0} remains constant to within $3\times10^{-14}$ and equals $\bar\omega^2(0)-\bar\nu^2/4$ ($1$ and $0.9975$ for $\bar\nu=0$ and $0.1$), and the two forms of each invariant agree to better than $3\times10^{-11}$ in relative terms. These results confirm that $I$ and $J$, including the electrostatic term and the damping, are exact first integrals of the reduced equations for $\bar d$ and $\bar\alpha$. This statement refers to the Gaussian-reduced dynamics, not to the full fluid equations.

The obtained invariants \eqref{I} and \eqref{J} -- or equivalently, those in \eqref{I_int} and \eqref{J_int} -- characterize time-dependent planes in configuration space in which the action remains invariant.
Their time conservation imposes constraints on the plasma axial evolution in the Penning–Malmberg trap, ensuring confinement stability under the current considerations.  In fact, the center-of-mass invariant $I$ ensures that any change in the auxiliary scaling $\rho(t)$, which reflects the externally driven damped confinement, must be compensated by a corresponding adjusting evolution of $\bar d(\tau)$, preventing the plasma disaggregation breakup.  Similarly, the width invariant $J$  restricts the $\bar\alpha(\tau)$ --  the effective confinement encoded in $\rho(\tau)$ must preserve the invariant combination of $\bar\alpha$, $\dot{\bar\alpha}$.  The existence of the exhibited invariants shows that electron-neutral plasma manipulation in Penning–Malmberg traps requires coherent evolution of $\bar d(\tau)$, $\bar\alpha(\tau)$, and $\rho(\tau)$ -- deviations from the invariant structure lead to undesired collective excitations in the confined plasma. It would be interesting to track the invariants dynamical behavior in a controlled laboratory environment to check the effectiveness of the simplification assumptions in our present approach.

\section{Conclusion}
We have studied a quasi-1D, cold, collisional electron--neutral plasma in a slowly varying harmonic trap, as in adiabatic cooling in Penning--Malmberg devices \cite{gabrielse2011adiabatic, manfredi2012adiabatic}. A dissipative variational principle combined with a Gaussian density ansatz \cite{AlencarSoareThibes2026, fer1, fer3, fer4, fer5} reduced the fluid equations to two effective modes: a damped, time-dependent oscillator for the center of mass $\bar d(\tau)$, and the same oscillator with a constant electrostatic force for the width $\bar\alpha(\tau)$.

For $\dot{\bar\omega}/\bar\omega^2\ll1$ and $\bar\nu\ll\bar\omega$, we obtained explicit damped WKB solutions for both modes, written in terms of an effective frequency, Eq.~\eqref{eq:freq_eff}. These solutions agree with numerical integration to $\mathcal{O}(10^{-3})$. Weak damping reduces the breathing amplitude of the width and, consequently, the temperature excursions given by the polytropic relation.

Using Noether's theorem, we derived exact invariants for both modes, including dissipation and time-dependent confinement. The center-of-mass invariant is of Lewis--Ermakov type, built from a generalized damped Pinney equation, while the width invariant extends it to the electrostatic force and generalizes known results for forced damped oscillators~\cite{ray1982invariants}. Both are conserved to the integration error, unlike the instantaneous energies.

These results hold for the Gaussian-reduced dynamics, not for the full fluid equations, and thermal pressure was used only as a diagnostic. Including it in the Lagrangian, going beyond the Gaussian profile, and testing the invariants experimentally are natural next steps.

\subsection*{Acknowledgments}
RT acknowledges partial funding from the Brazilian agency Conselho Nacional de Desenvolvimento Científico e Tecnológico (CNPq) under grant number 305876/2026-0.

\bibliographystyle{apsrev4-2}
\bibliography{apssamp}

\end{document}